\documentclass[%
reprint,
 superscriptaddress,
 amsmath,amssymb,
 aps,
pra,
]{revtex4-2}

\usepackage{graphicx}
\usepackage{dcolumn}
\usepackage{bm}
\usepackage{xcolor}

\begin{document}

\preprint{APS/123-QED}

\title{The Quantum Maze Optimization Problem:\\A Discrete-Time Quantum Stochastic Walk Model}

\author{Artem Kandaurov}
\affiliation{Department of Physics, Faculty of Nuclear Sciences and Physical Engineering, Czech Technical University in Prague, B\v
rehov\'a 7, 115 19 Praha 1 - Star\'e M\v{e}sto, Czech Republic}

\author{Aur\'el G\'abris}
\affiliation{Department of Physics, Faculty of Nuclear Sciences and Physical Engineering, Czech Technical University in Prague, B\v
rehov\'a 7, 115 19 Praha 1 - Star\'e M\v{e}sto, Czech Republic}
\affiliation{Department of Quantum Technologies, Institute for Solid State Physics and Optics, HUN-REN Wigner Research Centre for Physics, 1525 P.O. Box 49, Hungary}

\author{Igor Jex}
\affiliation{Department of Physics, Faculty of Nuclear Sciences and Physical Engineering, Czech Technical University in Prague, B\v
rehov\'a 7, 115 19 Praha 1 - Star\'e M\v{e}sto, Czech Republic}

\author{Ludv\'ik Cigna}
\affiliation{Department of Physics, Faculty of Nuclear Sciences and Physical Engineering, Czech Technical University in Prague, B\v
rehov\'a 7, 115 19 Praha 1 - Star\'e M\v{e}sto, Czech Republic}
\affiliation{Department of Physics, Arnold Sommerfeld Center for Theoretical Physics, Ludwig-Maximilians-Universit\"at M\"unchen, Theresienstrasse 37, 80333 M\"unchen, Germany}

\author{Hsi-Sheng Goan}
\affiliation{Department of Physics, National Taiwan University, Taipei, Taiwan}
\affiliation{Center of Quantum Science and Engineering, National Taiwan University, Taipei}
\affiliation{Physics Division, National Center for Theoretical Sciences, Taipei, Taiwan}

\author{Hagen-Henrik Kowalski}
\affiliation{Bundesdruckerei GmbH. Kommandantenstr. 18 10969 Berlin, Germany}

\author{Ali Abedi}
\affiliation{Bundesdruckerei GmbH. Kommandantenstr. 18 10969 Berlin, Germany}

\date{\today}

\begin{abstract}
We propose a reinforcement learning framework for optimizing discrete time quantum stochastic walks in dynamic quantum maze environments. We use a bipartite lattice structure with unitary quantum walk operators, which give precise control over the evolution of the walker as the agent modifies the maze topology by adding or removing connections. Within a fixed number of actions, the agent learns to reshape the maze to maximize the escape probability to an absorbing sink node. A key feature of the model is a stochastic coin mechanism that enables continuous interpolation between coherent quantum and classical random walk dynamics. Our results show that, without control, transport to the sink is maximal at low but non-zero stochasticity, and that the trained agent improves transport at every stochasticity level.
\end{abstract}

\maketitle


\section{\label{sec:introduction}Introduction}

The intersection of quantum control and artificial intelligence is proving to be a promising direction~\cite{dunjko2018machine}. As quantum devices become more powerful, there is a growing interest in using learning algorithms to control, optimize, and understand quantum systems~\cite{bukov2018reinforcement,cerezo2021variational,baireuther2018machine}.

Controlling quantum systems requires learning how to select actions based on the evolving state of the system. Reinforcement learning (RL) is particularly well suited to this task, as it learns a policy directly through interaction with an environment rather than from a fixed labeled dataset~\cite{sutton1998reinforcement}. In RL, an agent repeatedly observes the state of its environment, takes an action, and receives a reward, and it learns a policy that maximizes the accumulated reward; the framework is described in more detail in Sec.~\ref{sec:reinforcement_learning}. In quantum systems, RL has been applied to optimize processes such as state preparation~\cite{bukov2018reinforcement} and error correction~\cite{fosel2018reinforcement}.

Tasks related to quantum walks are an especially intriguing application area of RL. Quantum walks are a general framework used to model transport, database search, and information processing and propagation in quantum systems~\cite{mulken2011continuous,portugal2013quantum}. Quantum walks have also been implemented experimentally on a wide range of platforms, including photonic and trapped-ion systems~\cite{rohde_multi-walker_2011,elster_quantum_2015,huerta_alderete_quantum_2020}.

By embedding quantum walks in structured environments, one can study how learning agents interact with and influence quantum evolution. A significant contribution to this area was made in an article by \citet{dalla_pozza_quantum_2022}, where the quantum maze problem was investigated. In that work, the walker follows a continuous time quantum stochastic walk on a two-dimensional lattice graph, in which a parameter $p$ interpolates between a continuous time quantum walk (CTQW), i.e., coherent evolution under a Hamiltonian given by the graph connectivity~\cite{mulken2011continuous}, and a classical random walk. The agent learns to modify the maze topology by adding or removing connections, with the aim of directing the quantum walker toward a predefined sink node, i.e., a location where probability amplitude is irreversibly removed from the system. The trained agent improves transport in both the quantum and the classical regime, and a small amount of noise already makes the uncontrolled transport nearly optimal.

Here, we propose an alternative method based on discrete time quantum walks (DTQW), where the agent modifies the quantum maze topology between steps of the walk. In a DTQW, the walker instead evolves in discrete steps: it carries an internal coin state, and each step applies a coin operator followed by a coin-conditioned shift to a neighboring node~\cite{aharonov1993quantum,portugal2013quantum}. The dynamic maze topology requires the quantum dynamics to locally account for the presence or absence of individual connections, similarly to DTQWs on dynamical percolation graphs, where edges change between steps~\cite{elster_quantum_2015}; here, the changes are chosen by the agent. To achieve this, the quantum maze is represented by a bipartite lattice, with auxiliary sub-lattice nodes introduced between the original lattice nodes. These nodes determine whether the walker is transmitted or reflected at each connection according to the current maze topology.

In our model, the interpolation between purely quantum and classical behavior is realized in discrete time by a stochastic coin operator, yielding a discrete time quantum stochastic walk~\cite{schuhmacher_quantum_2021}. Quantum stochastic walks contain both the quantum and the classical random walk as limiting cases~\cite{whitfield_quantum_2010}. In quantum transport, such a combination of coherent and incoherent dynamics can outperform both the purely quantum and the purely classical limits~\cite{rebentrost2009environment,caruso_universally_2014}. This construction provides a discrete time framework for investigating whether intermediate stochasticity can enhance transport, in the spirit of environment-assisted quantum transport (ENAQT)~\cite{rebentrost2009environment}.

The aim of this paper is to formulate the quantum maze problem within a discrete time quantum stochastic walk framework and to investigate how the stochasticity of the walk affects both the uncontrolled transport to the sink and the improvement achieved by a reinforcement learning agent.

The paper is organized as follows. Section~\ref{sec:preliminaries} reviews the quantum maze problem and reinforcement learning. Section~\ref{sec:methods} introduces the discrete time quantum dynamics, the stochastic coin, and the learning setup. Section~\ref{sec:results} presents the transport without control and with the trained agent. Section~\ref{sec:conclusions} discusses the results and concludes the paper.

\section{\label{sec:preliminaries}Preliminaries}

\subsection{\label{sec:quantum_maze}Quantum Maze}

The quantum maze problem considers a quantum walker navigating a quantum maze whose topology is dynamically modified by an agent~\cite{dalla_pozza_quantum_2022}. The quantum maze is represented by a two-dimensional lattice graph, encoded through an adjacency matrix $A$, where each element $A_{ij} = 1$ indicates the presence of an undirected connection between nodes $v_i$ and $v_j$, and $A_{ij} = 0$ otherwise.

The walker is initialized at a predefined start node and during its evolution may reach a predefined sink node. The sink acts as an absorbing state, where any probability amplitude reaching the node is irreversibly removed from the system, preventing it from returning to the maze. The cumulative probability absorbed by the sink therefore represents the probability that the walker has successfully reached the maze exit.

At specific steps of the quantum walk, the agent can modify the maze topology by altering the adjacency matrix $A$. The set of available actions is:

\begin{itemize}
    \item removing an existing connection in the maze,\\i.e. setting $A_{ij} = 0$ for selected nodes $(v_i,v_j)$;
    \item adding a new connection between adjacent nodes,\\i.e. setting $A_{ij} = 1$ for selected nodes $(v_i,v_j)$;
    \item leaving the topology unchanged.
\end{itemize}

\begin{figure}
    \includegraphics[width=0.4\textwidth]{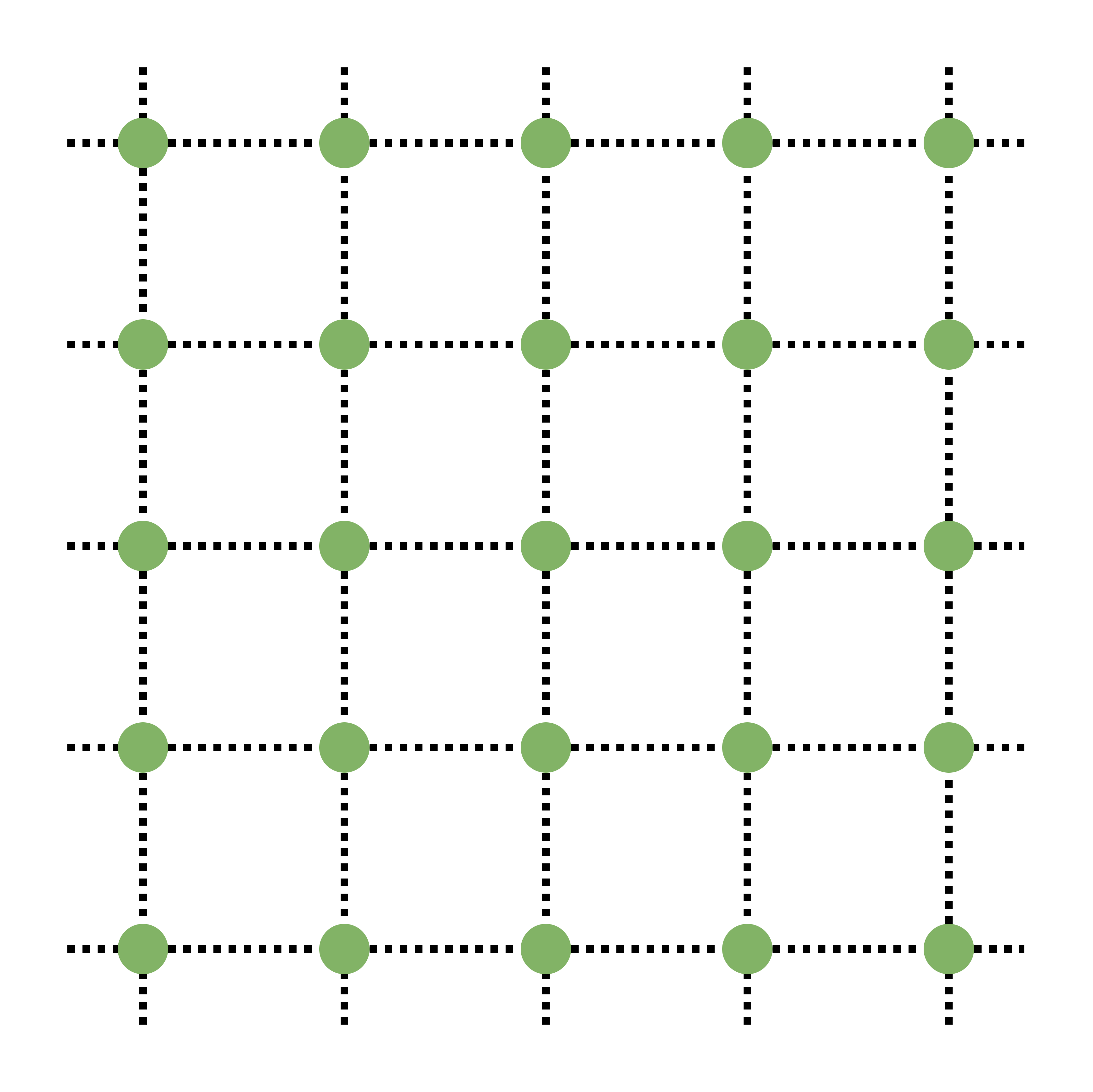}
    \caption{Positional lattice for a $5 \times 5$ quantum maze with dotted lines indicating possible connections between nodes.}
    \label{fig:dqm_positional}
\end{figure}

The total number of allowable connections modifications is constrained by the maze’s fixed size and by the definition of a 2D lattice graph where each node can be connected to maximally four immediate neighbors (up, down, left, right). This structural limitation defines the maximum number of connection pairs $(i,j)$ that can be added or removed.

The quantum walker explores the maze through coherent propagation along multiple paths. The agent’s goal is to dynamically optimize the maze structure to maximize the cumulative escape probability to the sink node within a fixed evolution interval. Formally, the objective is to learn an optimal policy $\pi^{*}$:
\begin{equation}
    \pi^{*}
    =
    \underset{\pi}{\operatorname{arg\,max}}\;
    p_{\mathrm{exit}}^{\pi}(\tau_{\mathrm{f}}),
\end{equation}
where \(p_{\mathrm{exit}}^{\pi}(\tau_{\mathrm{f}})\) is the cumulative escape probability under policy \(\pi\) at a prescribed final evolution point \(\tau_{\mathrm{f}}\).

\subsection{\label{sec:reinforcement_learning}Reinforcement Learning}

Reinforcement learning (RL) is a branch of machine learning in which an agent learns to make sequential decisions by interacting with an environment~\cite{sutton1998reinforcement}. Reinforcement learning has been successfully applied to various classical problems, including robotics~\cite{kober2013reinforcement} and playing games~\cite{mnih2013playing}. In recent years, its application has been extended to quantum systems starting a new field of quantum reinforcement learning (QRL), where the environment often includes quantum dynamics and the agent learns to control or manipulate quantum states~\cite{bukov2018reinforcement}.

Unlike supervised learning, RL does not rely on labeled datasets, but instead uses feedback in the form of rewards to guide the learning process. The agent observes the current state of the environment, selects an action from a predefined set, and receives a reward resulting from that action. A policy $\pi(a \mid s)$ specifies the probability of selecting action $a$ when the environment is in state $s$. Through repeated interaction with the environment, the agent learns a policy that maximizes the expected return. This interaction is organized into episodes, i.e. self-contained sequences of steps that begin from an initial state and end once a terminal condition is met or a fixed number of steps has been performed, after which the environment is reset and a new episode begins.

Formally, reinforcement learning problems are modeled as Markov decision processes (MDP)~\cite{sutton1998reinforcement}, defined by the tuple $(\mathcal{S}, \mathcal{A}, P, R)$, where:
\begin{itemize}
    \item $\mathcal{S}$ is the set of possible environment states;
    \item $\mathcal{A}$ is the set of possible actions;
    \item $P(s'|s,a)$ is the transition probability of moving from state $s$ to $s'$ after taking action $a$;
    \item $R(s,a)$ is the expected immediate reward received after performing action $a$ in state $s$.
\end{itemize}

The agent's objective is to find an optimal policy $\pi^{*}$ that maximizes the expected return, defined as the sum of discounted future rewards~\cite{sutton1998reinforcement}:
\begin{equation}
V^\pi(s) = \mathbb{E}_\pi \left[ \sum_{t=0}^{\infty} \gamma^t R(s_t, a_t) \,\bigg|\, s_0 = s \right],
\end{equation}
where $\gamma \in [0,1)$ is the discount factor that controls the importance of future rewards and $V^\pi$ is the expected cumulative discounted reward obtained when starting from a given state and following a given policy.

A widely used method for solving MDP is Q-learning, a reinforcement learning algorithm that learns the optimal action-value function~\cite{watkins1992q}. Q-learning assigns to each state-action pair $(s,a)$ a value $Q(s,a)$, representing the expected return obtained by taking action $a$ in state $s$ and thereafter following the optimal policy. During training, these values are updated iteratively using the Bellman update rule~\cite{watkins1992q}:
\begin{equation}
\begin{split}
Q(s_t,a_t) \leftarrow Q(s_t,a_t) + {} &\\
\alpha \Big[ r_{t+1} + \gamma \max_{a'} Q(s_{t+1},a') &- Q(s_t,a_t) \Big],
\end{split}
\end{equation}
where \(\alpha \in (0,1]\) is the learning rate, \(r_{t+1}\) is the reward received after taking action \(a_t\), and \(\gamma\) is the discount factor. After training, a deterministic policy is obtained by selecting the action with the highest Q-value in each state.

\section{\label{sec:methods}Methods}

In the proposed framework, we model the quantum maze problem using a discrete time quantum walk (DTQW). Stochasticity is introduced through a stochastic coin mechanism that interpolates between coherent quantum and classical random walk dynamics. The discrete approach provides better control over the system, allowing the reinforcement learning agent to act between steps of the quantum walk. This step-wise structure naturally aligns with the episodic nature of reinforcement learning and allows for dynamic changes in the walker's environment between steps while keeping the step operator unitary.

\begin{figure}
    \includegraphics[width=0.4\textwidth]{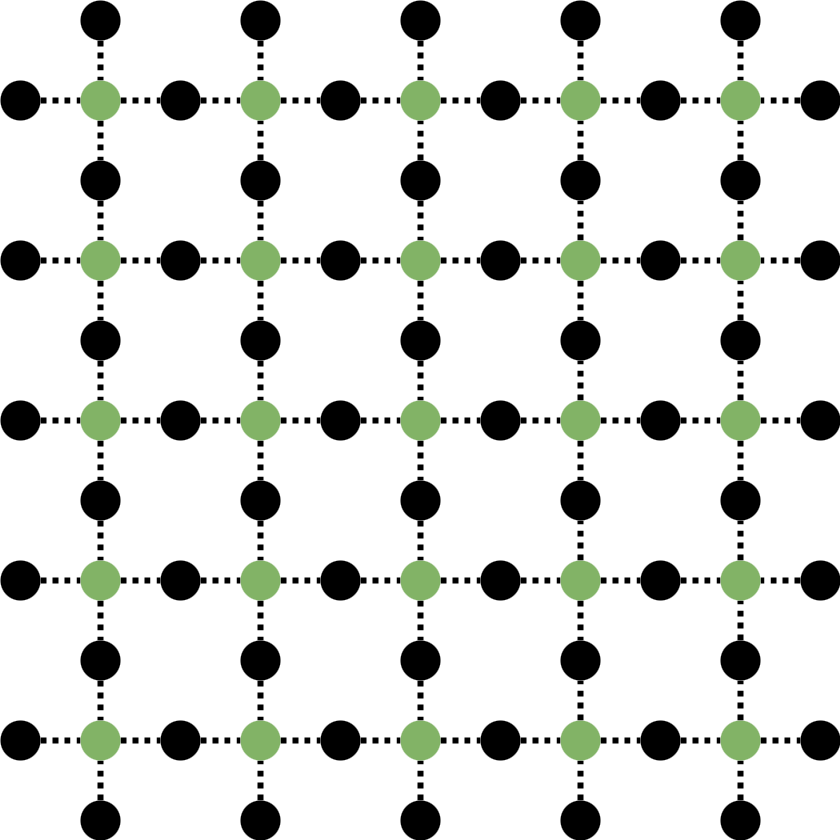}
    \caption{Extended lattice for a $5 \times 5$ quantum maze with the positional nodes (green) and the auxiliary sub-lattice nodes (black).}
    \label{fig:dqm_sublattices_map}
\end{figure}

\subsection{Discrete Time Quantum Dynamics}

The quantum maze is constructed as a two-dimensional lattice graph, where each node is connected to its nearest neighbors, as illustrated in Fig.~\ref{fig:dqm_positional}. Depending on its position within the lattice, each node has between two and four neighboring nodes. This positional lattice represents all possible positions that the quantum walker can occupy. Its nodes correspond directly to those defined by the adjacency matrix $A$ from the problem definition.

To enable dynamic modification of the maze topology, the positional lattice is extended by introducing auxiliary sub-lattice nodes between every pair of adjacent positional nodes. These additional nodes represent individual connections between neighboring positions, allowing each connection to be added or removed independently. Consequently, the quantum walker evolves by alternating between positional and auxiliary sub-lattice nodes, providing a natural mechanism for implementing transmission across existing connections or reflection from removed ones~\cite{elster_quantum_2015}. The resulting bipartite maze structure is illustrated in Fig.~\ref{fig:dqm_sublattices_map}.

The introduction of auxiliary sub-lattice nodes enlarges the set of positions available to the walker. Consequently, the lattice Hilbert space is defined over both the positional nodes and the auxiliary sub-lattice nodes. The total Hilbert space of the system is then expressed as:
\begin{equation}
\mathcal{H} = \mathcal{H}_{\text{coin}} \otimes \mathcal{H}_{\text{lattice}},
\end{equation}
where $\mathcal{H}_{\text{coin}}$ is a four-dimensional coin space, and $\mathcal{H}_{\text{lattice}}$ spans the positional and auxiliary sub-lattice nodes of the bipartite graph. Formally, the definition is:
\begin{equation}
\mathcal{H}_{\text{coin}} = \mathrm{span}\{|\!\leftarrow\rangle,|\!\rightarrow\rangle,|\!\uparrow\rangle,|\!\downarrow\rangle\},
\end{equation}
\begin{equation}
\mathcal{H}_{\text{lattice}} = \mathrm{span}\{|i\rangle : i \in \mathcal{V}\},
\end{equation}
where $\mathcal{V} = \mathcal{V}_{\mathrm{pos}} \cup \mathcal{V}_{\mathrm{sub}}$ is the union of the positional and sub-lattice nodes. Throughout, $v_{uw} \in \mathcal{V}_{\mathrm{sub}}$ denotes the auxiliary sub-lattice node placed between the adjacent positional nodes $v_u$ and $v_w$, and $\mathcal{V}_{\mathrm{bd}} \subset \mathcal{V}_{\mathrm{sub}}$ denotes the sub-lattice nodes on the outer boundary of the extended lattice, which do not lie between two positional nodes.

\begin{figure}
    \includegraphics[width=0.4\textwidth]{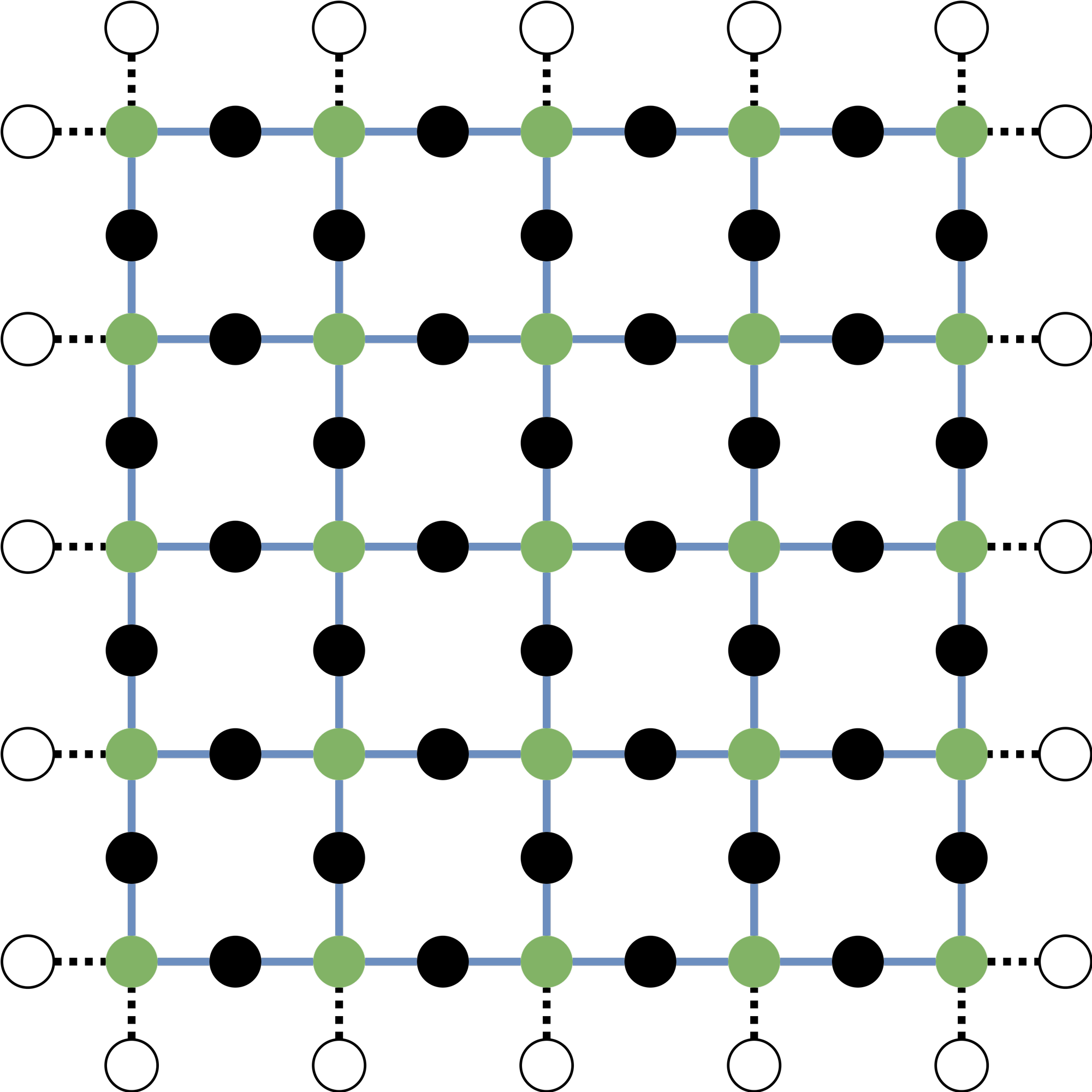}
    \caption{Extended lattice for a $5 \times 5$ quantum maze with all connections present, showing the positional nodes (green) and the auxiliary sub-lattice nodes (black: transmitting, white: reflective).}
    \label{fig:dqm}
\end{figure}

Each step of the proposed discrete time quantum dynamics consists of the following four operations, applied in the given order:
\begin{enumerate}
    \item Apply the Grover coin operator $G$:
    \begin{equation}
    G = \frac{1}{2}
    \begin{pmatrix}
    -1 & 1 & 1 & 1 \\
    1 & -1 & 1 & 1 \\
    1 & 1 & -1 & 1 \\
    1 & 1 & 1 & -1 \\
    \end{pmatrix}.
    \end{equation}
    \item Apply a shift operator $S$ that moves the walker on the bipartite graph to the adjacent node in the direction $\textit{d} \in \{\leftarrow,\rightarrow,\uparrow,\downarrow\}$ encoded in $\mathcal{H}_{\text{coin}}$:
    \begin{equation}
    S = \sum_{\textit{d}} |\textit{d}\rangle\langle\textit{d}| \otimes T_{\textit{d}},
    \end{equation}
    where $T_{\textit{d}}$ moves the walker to the adjacent node in direction $\textit{d}$. Since the coin acts only on positional nodes, a walker on an auxiliary node always continues along its connection.
    \item Apply the topology-dependent coin operator $C(A)$, which reflects the coin direction on the sub-lattice nodes of the connections missing from the current maze topology $A$ and leaves it unchanged everywhere else:
    \begin{equation}
    C(A) = \sum_{v \in \mathcal{V}} \big( \chi_v^A \mathbb{I}_4 + (1 - \chi_v^A) R \big) \otimes |v\rangle\langle v|,
    \end{equation}
    where the transmission indicator:
    \begin{equation}
    \chi_v^A =
    \begin{cases}
    A_{uw}, & v = v_{uw} \in \mathcal{V}_{\text{sub}}, \\
    0, & v \in \mathcal{V}_{\text{bd}}, \\
    1, & v \in \mathcal{V}_{\text{pos}},
    \end{cases}
    \end{equation}
    is defined at every node and takes only the values $0$ and $1$, so that each node contributes either $\mathbb{I}_4$ or $R$ and $C(A)$ is unitary for any topology $A$. The reflection operator $R = \sum_{\textit{d}} |\overline{\textit{d}}\rangle\langle\textit{d}|$, with $\overline{\textit{d}}$ the direction opposite to $\textit{d}$, reflects the propagation direction. Since the boundary nodes are always reflective, as shown in Fig.~\ref{fig:dqm}, the walker bounces back at the edge of the maze.
    \item Apply the shift operator $S$ again to return the walker to the positional lattice, thereby completing one full step.
\end{enumerate}

Combining the four operations yields the topology-dependent evolution operator corresponding to a single step of the discrete time quantum dynamics:
\begin{equation}
U(A) = S \cdot C(A) \cdot S \cdot \left( G \otimes \mathbb{I}_\text{lattice} \right),
\label{eq:evolution}
\end{equation}
where $\mathbb{I}_\text{lattice}$ is the identity operator on $\mathcal{H}_{\text{lattice}}$.

\begin{figure}
    \includegraphics[width=0.4\textwidth]{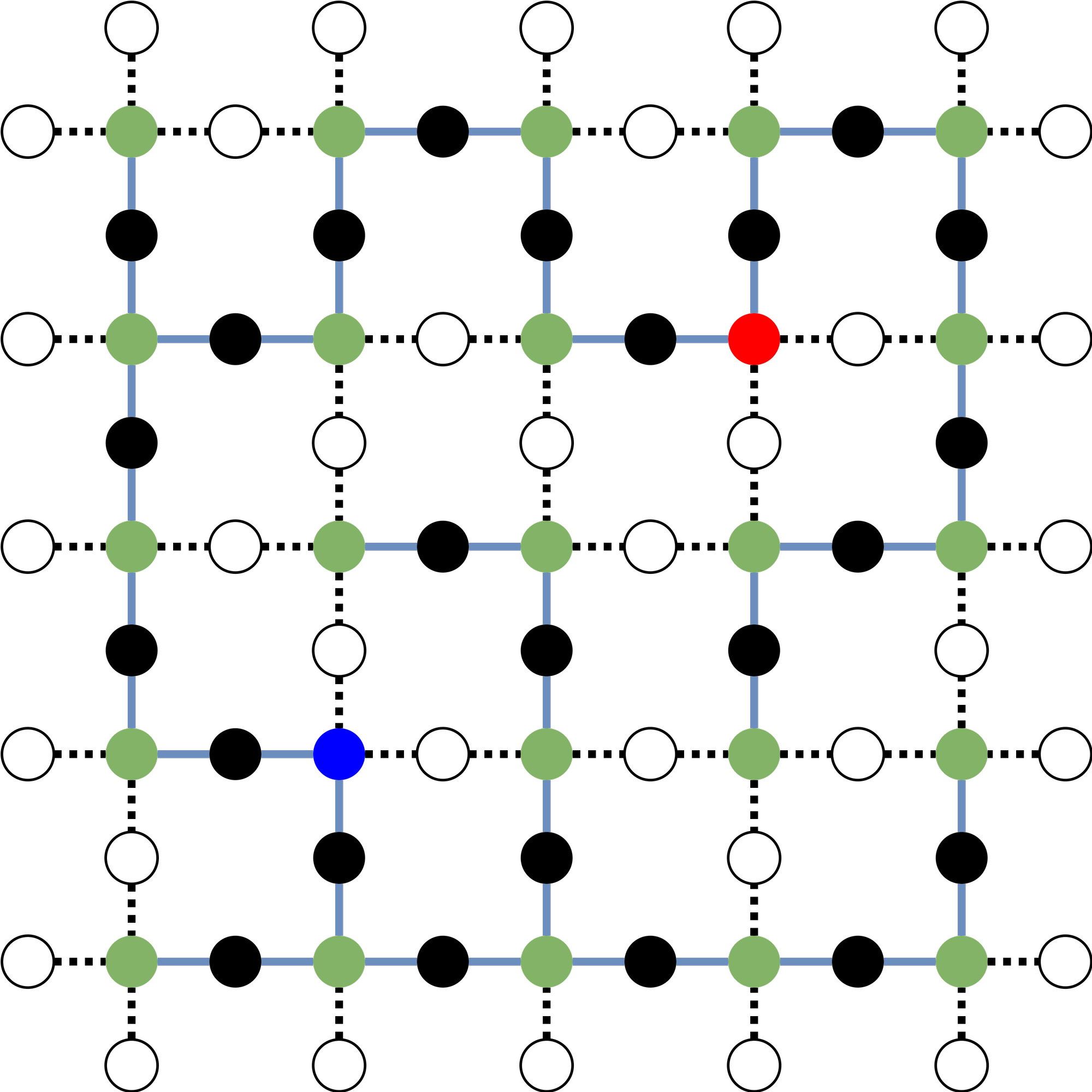}
    \caption{Example of a $5 \times 5$ quantum maze with non-trivial topology, a start node (blue) and a sink node (red).}
    \label{fig:dqm_example}
\end{figure}

The walker is initialized at the predefined start node $v_0$ (blue in Fig.~\ref{fig:dqm_example}) in an equal superposition of the four coin directions:
\begin{equation}
|\psi_0\rangle = \frac{1}{2} \left( |\!\leftarrow\rangle + |\!\rightarrow\rangle + |\!\uparrow\rangle + |\!\downarrow\rangle \right) \otimes |v_0\rangle.
\end{equation}
This is a coin state that is invariant under all symmetries of the square lattice, so the walker starts without a preferred direction.

The sink node $s$ (red in Fig.~\ref{fig:dqm_example}) is modeled as a perfect absorber. After every full step of the dynamics, the projector $P$:
\begin{equation}
P = \mathbb{I}_4 \otimes \left( \mathbb{I}_\text{lattice} - |s\rangle\langle s| \right)
\end{equation}
is applied to the state, irreversibly removing the population that has reached the sink. Writing the state of the walker as a density matrix $\rho$, one full step of the dynamics is given by:
\begin{equation}
\rho_{t+1} = P \, U(A_t) \rho_t \, U^\dagger(A_t) P.
\label{eq:sink_step}
\end{equation}

The resulting evolution is trace decreasing, and the cumulative probability absorbed by the sink after $t$ steps is:
\begin{equation}
p_{\text{exit}}(t) = 1 - \mathrm{Tr}\,\rho_t.
\label{eq:sink_probability}
\end{equation}

\subsection{Stochastic Quantum Coin}

To introduce controlled randomness into the system, we extend the quantum walk with a stochastic coin operator that interpolates between fully coherent quantum dynamics and classical probabilistic behavior, with the aim of improving transport efficiency.

Let $p \in [0,1]$ be the stochasticity parameter. For $p=0$, the evolution reduces to a fully coherent quantum walk. In contrast, $p=1$ fully decoheres the coin degree of freedom at every step, replacing it with the maximally mixed coin state. Let the unitary coin operator be defined as:
\begin{equation}
\mathcal{C} = G \otimes \mathbb{I}_\text{lattice},
\end{equation}
resulting in the following stochastic evolution of the system’s density matrix:
\begin{equation}
\rho' = (1 - p) \mathcal{C} \rho \mathcal{C}^\dagger + p \left( \frac{\mathbb{I}_4}{4} \otimes \rho_{\text{pos}} \right),
\label{eq:stochastic_coin}
\end{equation}
where $\rho_{\text{pos}} = \mathrm{Tr}_{\text{coin}}(\rho)$ is the reduced density matrix obtained by tracing out the coin degree of freedom.

This defines a quantum channel that, with probability $1-p$, applies the coin operator coherently, and with probability $p$, discards all coin coherence and replaces the coin state with the maximally mixed state, independent of position. In the latter case, the walker's propagation direction at each step is effectively chosen at random. Intermediate values of $p$ interpolate smoothly between complete coin decoherence and the fully coherent case, while preserving complete positivity and trace preservation. In the full dynamics, this channel replaces the unitary coin operation $G \otimes \mathbb{I}_\text{lattice}$ in Eq.~(\ref{eq:evolution}). For $p=1$, an initially localized state remains diagonal in the position basis, and the dynamics reduce to a classical random walk, in which the walker moves in a uniformly random direction at each step and remains in place if the corresponding connection is absent.

\begin{figure*}[t]
    \centering
    \includegraphics[width=\textwidth]{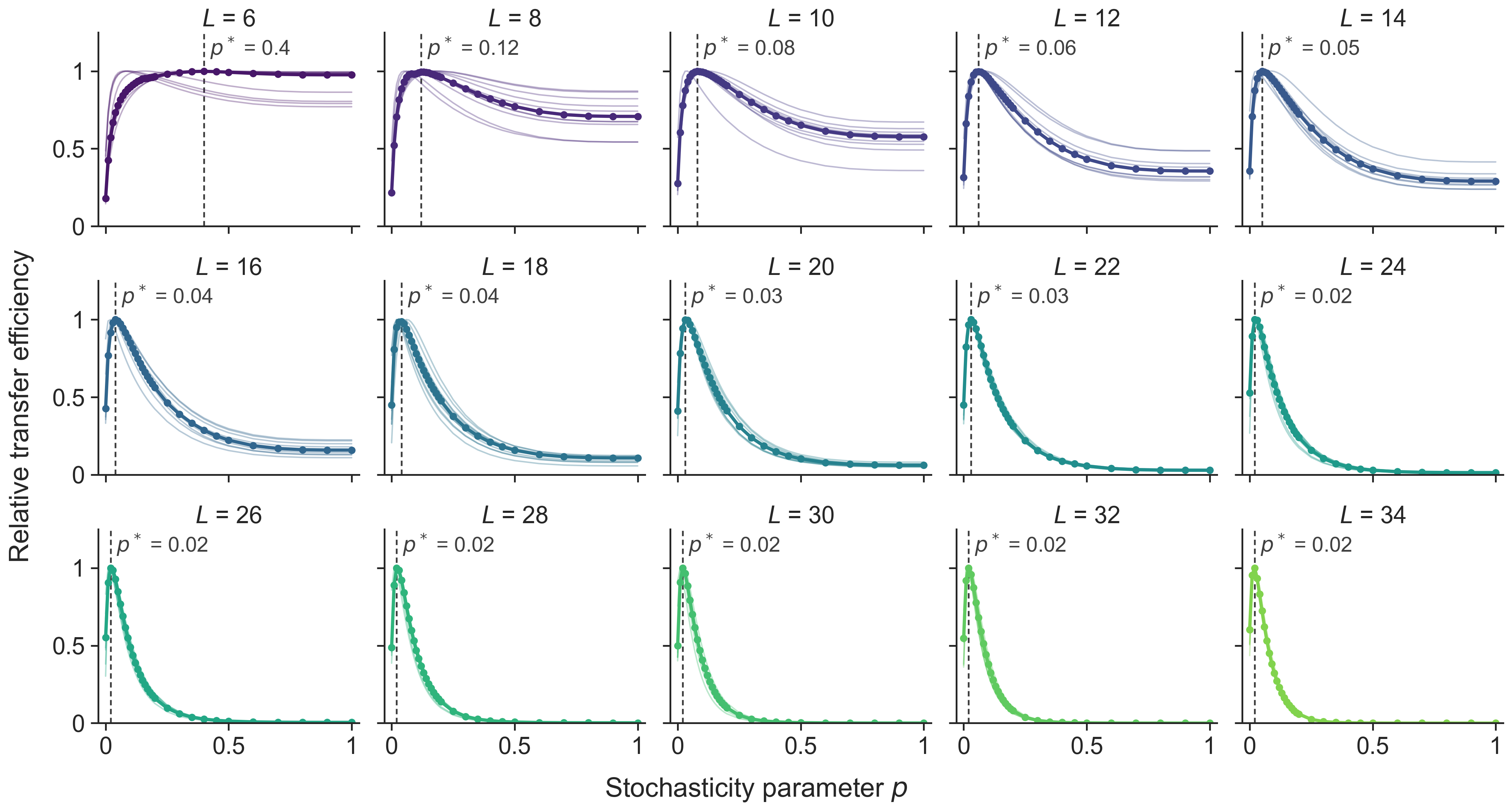}
    \caption{Relative transfer efficiency of the no-action baseline after 120 steps for $6 \times 6$ perfect mazes, grouped by the shortest path length $L$ between the start and sink nodes, ten mazes per group. The relative transfer efficiency is the sink probability of each maze divided by its own maximum over $p$. Faint lines show individual mazes, bold lines their median, and dashed lines the optimal stochasticity $p^*$, the grid point at which the median peaks. The parameter $p$ is sampled in steps of $0.01$ for $p \leq 0.2$, $0.05$ up to $p = 0.5$, and $0.1$ above.}
    \label{fig:baseline-L}
\end{figure*}

\subsection{Reinforcement Learning}

The quantum maze topology is dynamically modified by an agent trained using reinforcement learning. The walker evolves according to quantum dynamics determined by the stochastic coin mechanism, the shift operator, the current maze topology, and the sink is described by a completely positive trace non-increasing map. By updating the adjacency matrix $A$ between quantum dynamics steps, the agent modifies this evolution by adding or removing specific connections in the quantum maze.

The location of the sink node is fixed but unknown to the agent. The agent observes the quantum walker position distribution over maze positional nodes and the current maze topology, but receives no explicit information about where the sink node is located, and must learn to maximize transport to the sink purely through interaction with the environment.

The feedback signal comes from an observed reward defined through the cumulative sink probability in Eq.~(\ref{eq:sink_probability}). This signal guides the learning process.

The agent’s objective is to learn a policy that maximizes the cumulative sink probability by selecting maze modifications that enhance transport of the walker to the sink. Formally, each agent–environment interaction consists of the agent receiving an observation $s_t$, selecting an action $a_t$, and receiving a reward $r_{t+1}$ after the subsequent quantum evolution.

The agent receives an observation, i.e., a classical representation of the quantum maze configuration, consisting of:
\begin{itemize}
    \item the vector of position probabilities $\text{v}$:
    \begin{equation}
        \text{v} = (\rho_{\mathrm{pos}})_{ii},
    \end{equation}
    where $i \in \mathcal{V}_{\mathrm{pos}}$ runs over all positional nodes;
    \item the maze topology represented by the adjacency matrix \(A\);
    \item the fraction of the action budget already used, i.e. the number of actions taken so far divided by the total number of actions.
\end{itemize}

The agent’s action space is defined as binary modifications of the maze topology. Each action either adds an absent connection or removes an existing one in the adjacency matrix, or is an empty action that leaves the topology unchanged, so that maze reconfiguration occurs incrementally.

The agent is allowed only a limited number of actions, referred to as the action depth, which are applied at steps distributed evenly across the episode. Between consecutive actions, the walk evolves freely under the current topology. Limiting the action budget keeps the initial topology relevant and forces the agent to find efficient modifications.

The reward signal is computed after each action from the increase in the cumulative sink probability of Eq.~(\ref{eq:sink_probability}) over the quantum dynamics steps performed since the previous action. The per-action rewards therefore sum to the total probability transferred to the sink over the episode, which defines the return optimized by the agent.

The agent is trained with the deep Q-network (DQN) algorithm~\cite{mnih2015human}, in which the action-value function $Q(s,a)$ is approximated by a fully connected neural network with two hidden layers of 256 and 128 neurons, taking the observation vector as input and returning one Q-value per action. To enable stable and sample-efficient learning, we employ standard DQN techniques that include experience replay, which stores and randomly samples past transitions to improve sample efficiency, and a target network, which stabilizes Q-value updates and is synchronized with the policy network. Actions during training are selected by an $\varepsilon$-greedy policy~\cite{mnih2015human}, with $\varepsilon$ decaying exponentially over the course of training. The network is optimized with the Adam optimizer~\cite{kingma2014adam}.

\setcounter{topnumber}{1}

\section{\label{sec:results}Results}

We study $6 \times 6$ perfect quantum mazes, in which exactly one path connects any two positional nodes, so that the initial topology contains no loops and no unreachable regions. All maze topologies are generated at random.

\begin{figure*}[t]
    \centering
    \includegraphics[width=\textwidth]{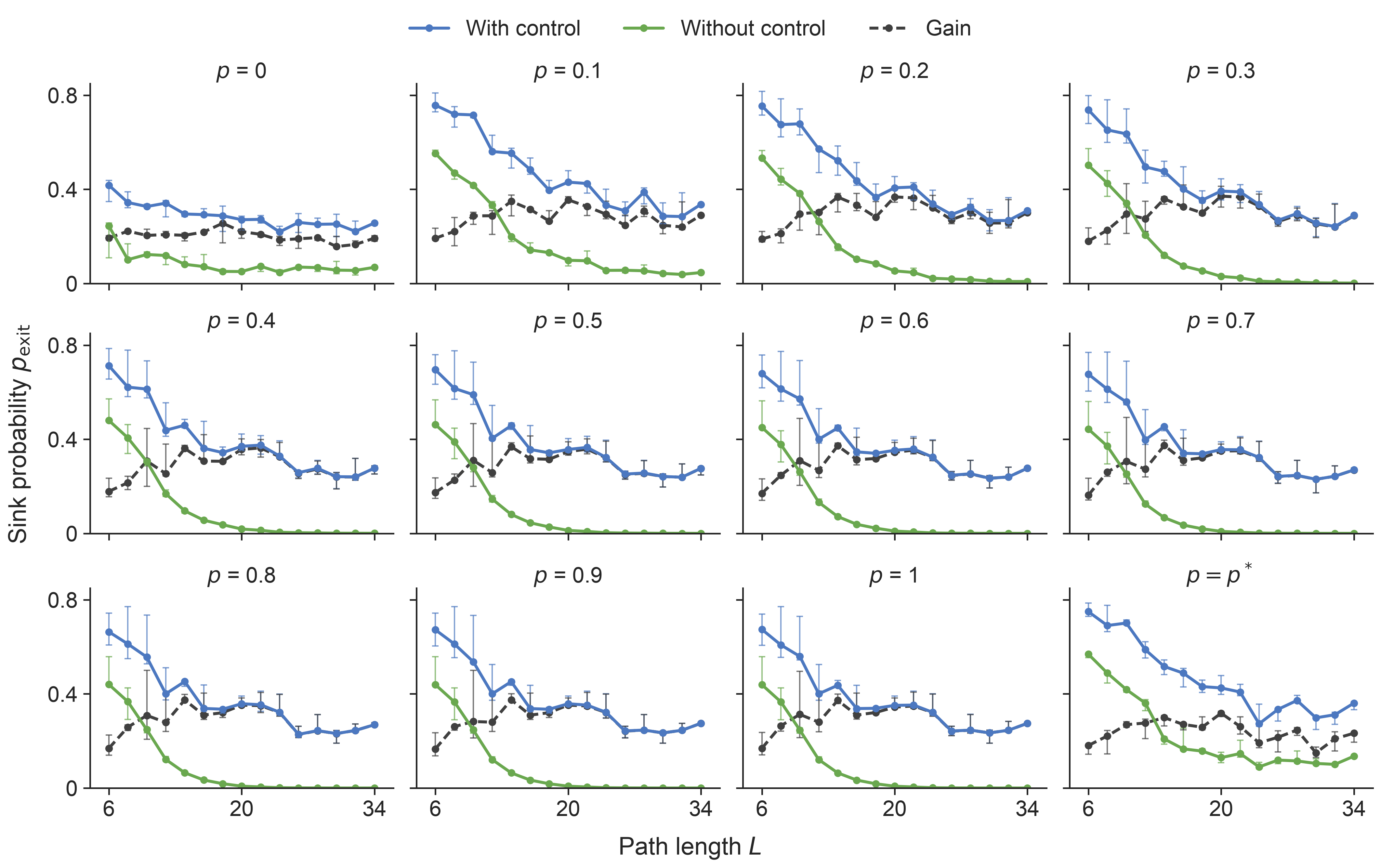}
    \caption{Cumulative sink probability $p_{\text{exit}}$ after 120 steps with control (blue) and without control (green), and the gain (gray), as a function of the path length $L$, one panel per stochasticity $p$. In the last panel, each maze is evaluated at its own optimal stochasticity $p^*$. Lines show the median over the five mazes of each $L$, and error bars the interquartile range.}
    \label{fig:control-L}
\end{figure*}

\subsection{\label{sec:free_evolution}Transport Without Control}

To characterize the uncontrolled dynamics, we first consider the no-action baseline, in which the walker evolves through the unmodified maze for 120 steps of the quantum dynamics. We computed it for $150$ perfect mazes, grouped by the length $L$ of the path between the start and sink nodes, measured in connections. Each group contains ten mazes, with $L \in \{6, 8, \dots, 34\}$ spanning the range from the minimum to the maximum possible on the $6 \times 6$ lattice. Because the attainable transport depends strongly on the topology, we normalize each maze by its own maximum over $p$ and refer to the result as the relative transfer efficiency, shown in Fig.~\ref{fig:baseline-L}. For each $L$, the optimal stochasticity $p^*$ is defined as the value of $p$ at which the median relative transfer efficiency peaks.

In all $150$ mazes, transport is maximal at an intermediate, non-zero stochasticity. A moderate amount of decoherence thus enhances transport, whereas stronger decoherence suppresses it. Such a non-monotonic dependence on noise is the characteristic feature of environment-assisted quantum transport~\cite{rebentrost2009environment}. The position of the optimum, however, depends on the path length. In the investigated mazes, $p^*$ decreases from $0.12$ at $L=8$ to $0.02$ for $L \geq 24$, roughly as $p^* \approx 0.65/L$. This trend does not extend to the shortest paths with $L=6$, for which the optimum is broad and located at $p^* \approx 0.4$.

The path length also determines whether the coherent or the classical walk transports the walker to the sink more efficiently. For short paths, the sink lies within reach of diffusive spreading. At $L=6$, the classical limit $p=1$ attains $98\%$ of the optimal transport, whereas the coherent walk at $p=0$ reaches only $18\%$. For long paths, the situation is reversed. The classical walk no longer reaches the sink within 120 steps, with a median sink probability below $10^{-3}$ for $L \geq 26$, whereas the coherent walk retains $41$ to $60\%$ of the optimal transport for $L~\geq~16$. The optimal stochasticity is therefore not universal but shifts towards the coherent limit as the distance to the sink grows. It nevertheless remains non-zero in every maze, so that transport in our framework is genuinely environment-assisted.

\subsection{\label{sec:learned_control}Transport With Learned Control}

For the controlled dynamics, we select five mazes for each path length $L$ from the ensemble of Sec.~\ref{sec:free_evolution}, $75$ mazes in total. The agent has an action depth of $N=4$, with the actions applied at evenly spaced steps of the 120~step walk. For each maze, a separate agent is trained for 5,000 episodes at every $p \in \{0, 0.1, \dots, 1\}$ and at the optimal stochasticity of the maze itself, which we also denote by $p^*$. After training, we evaluate the learned policy greedily and compare its cumulative sink probability $p_{\text{exit}}$ after 120 steps with the no-action baseline at the same $p$. We refer to the difference as the gain.

\begin{figure}[tb]
    \centering
    \includegraphics[width=\columnwidth]{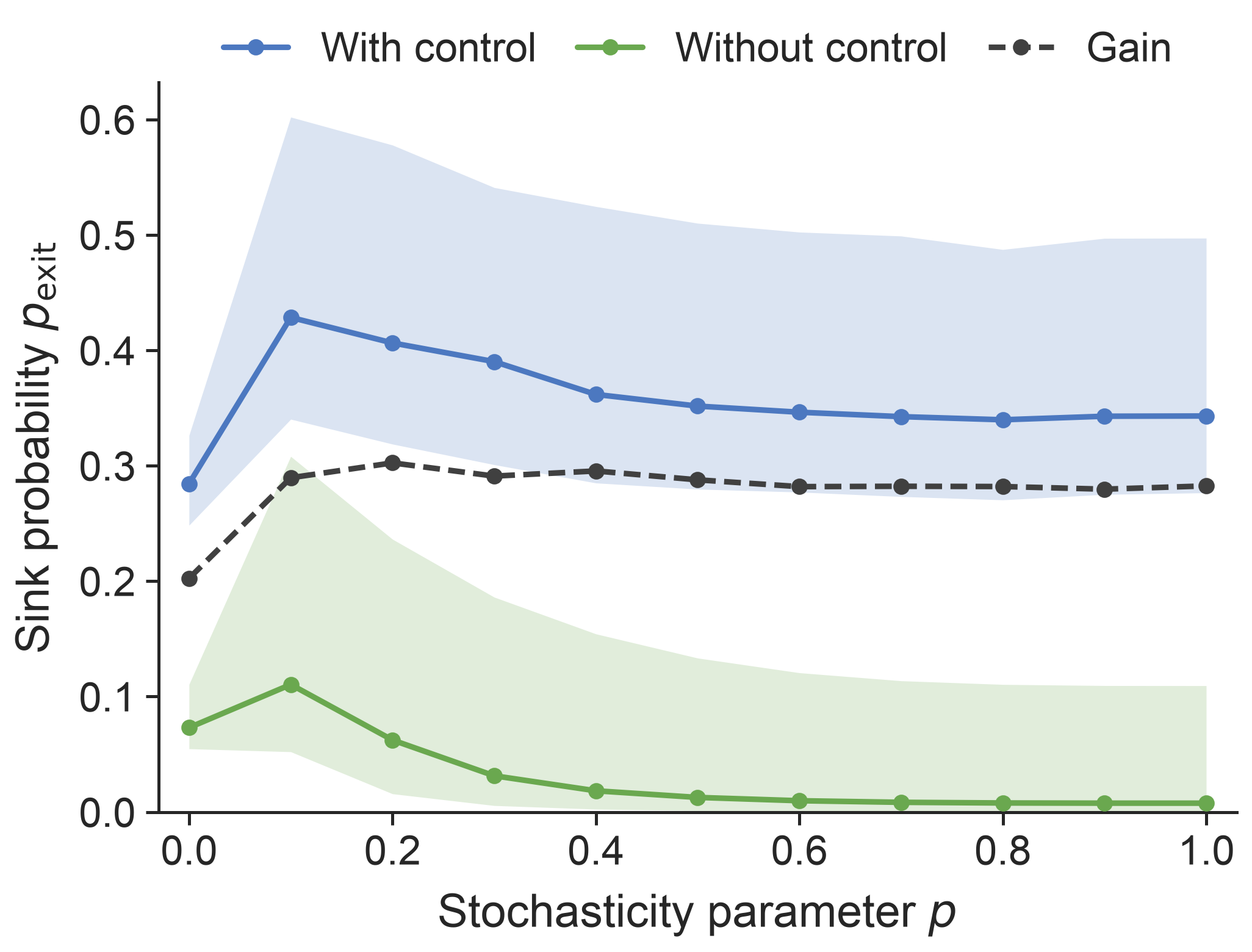}
    \caption{Cumulative sink probability $p_{\text{exit}}$ after 120 steps with control (blue) and without control (green), and the gain (gray), as a function of the stochasticity $p$. Lines show the median over all $75$ mazes, combining all path lengths $L$, and shaded areas the interquartile range, which reflects the spread between mazes. The gain is the median of the gain of each maze.}
    \label{fig:control-p}
\end{figure}

Figure~\ref{fig:control-L} shows the results for each path length $L$ and Fig.~\ref{fig:control-p} the median transport over all mazes as a function of $p$. Control improves transport at every stochasticity level. It does so in more than $99\%$ of the runs. In the remaining four runs, the learned policy matches the baseline. These runs belong to two mazes with short paths, $L=8$ and $L=10$, at low stochasticity $p \leq 0.2$, where the uncontrolled transport is already above $0.6$.

Without control, transport is largest at low stochasticity and almost vanishes towards the classical limit. With control, transport varies much less with $p$. It is lowest in the coherent limit, largest near $p=0.1$ and nearly constant for $p \geq 0.4$. The relative gain is therefore largest in the classical limit, mostly because the baseline approaches zero there.

The absolute gain behaves differently. It is smallest in the coherent limit $p=0$, in $60$ of the $75$ mazes. For $p \geq 0.1$, it is nearly constant, and no single value of $p$ gives the largest improvement.

Figure~\ref{fig:control-L} resolves the transport by path length, with one panel per value of $p$. Both the uncontrolled and the controlled transport decrease with $L$, while the gain shows no monotonic trend with $L$.

With control, the best stochasticity lies at low noise, $p \leq 0.2$, in $68$ of the $75$ mazes. The last panel of Fig.~\ref{fig:control-L} shows each maze at its own optimal stochasticity $p^*$. Without control, $p^*$ is by definition the best choice. With control, $p^*$ and $p=0.1$ give nearly the same transport, within $0.03$ in $46$ of the $72$ mazes for which $p^*$ is not a grid value. The agreement is closest for short paths. For long paths, $p^*$ more often gives lower transport than $p=0.1$. Control thus removes the advantage of tuning the noise precisely to $p^*$, while the coherent limit $p=0$ remains the least favorable.

\vspace*{0.5cm}
\section{\label{sec:conclusions}Conclusion}

We have introduced a discrete time formulation of the quantum maze problem, in which a reinforcement learning agent modifies the maze topology between steps of a discrete time quantum stochastic walk. The bipartite lattice with auxiliary sub-lattice nodes keeps the step operator unitary for any topology, and the stochastic coin interpolates continuously between coherent and classical dynamics.

Without control, some stochasticity improves transport in every tested maze, so that the framework exhibits genuine environment-assisted quantum transport. The optimum $p^*$ decreases with the path length $L$ to the sink. The classical limit transports more efficiently for short paths, and the coherent limit for long paths.

The trained agent improves transport at every stochasticity level. With control, transport varies much less with $p$. The gain is smallest in the coherent limit and nearly constant for $p \geq 0.1$. The best stochasticity with control lies at low noise, $p \leq 0.2$, and control at $p^*$ performs about as well as at $p=0.1$. The gain shows no monotonic trend with $L$, whereas the controlled transport still decreases with $L$.

Our study is limited to $6 \times 6$ perfect mazes, an action depth of $N=4$ and a single training run per point. Natural extensions include larger mazes and mazes with loops, other coin operators and noise models, and other reinforcement learning algorithms. Since DTQWs on dynamical percolation graphs have already been realized with time-multiplexed photons~\cite{elster_quantum_2015}, an experimental implementation of the learned control is another promising direction.

\begin{acknowledgments}
The authors acknowledge the financial support provided by the Bundesdruckerei. IJ and AG acknowledge the financial support from the European Union's research and innovation program under EPIQUE Project GA No.\ 101135288, and the Grant Agency of the Czech Republic GAČR under Grant No.\ 26-23973S. This work was supported by the Grant Agency of the Czech Technical University in Prague, grant No.\ SGS25/165/OHK4/3T/14.
\end{acknowledgments}

\vspace*{2.5cm}

\bibliography{apssamp}

\end{document}